\documentclass[12pt]{article}
\usepackage{mathrsfs}
\usepackage[hmargin=2.5cm,vmargin=2.8cm]{geometry}
 \usepackage{graphicx}
\usepackage{amsmath,amssymb,amsthm,mathtools}
\usepackage{bm}
\usepackage{xfrac}
  \usepackage{enumerate}
\usepackage{cite}
\usepackage{mathabx}
\usepackage{url}
\usepackage{float}
\usepackage{hhline}
\newcommand{\bey}{\begin{eqnarray}}
\newcommand{\eey}{\end{eqnarray}}
\usepackage{etoolbox}
\usepackage{braket}

\usepackage{lipsum}

\let\OLDthebibliography\thebibliography
\renewcommand\thebibliography[1]{
  \OLDthebibliography{#1} 
  \setlength{\parskip}{0pt}
  \setlength{\itemsep}{2pt plus 0.3ex}
}
 \usepackage{enumitem}
\setlist[itemize]{leftmargin=1.2em}
\setlist[enumerate]{leftmargin=1.2em}

\newcommand{\mbf}{\mathbf}
\begin{document}

\title{Scattering by gravitational cats}
  \author {Eleftherios Stamatelopoulos\footnote{eleftheriosstam@gmail.com} \; and Charis Anastopoulos\footnote{anastop@upatras.gr}  \\
 {\small Laboratory of Universe Sciences, Department of Physics, University of Patras, 26500 Greece} }
\maketitle

\begin{abstract}
We investigate the scattering of a quantum particle by a
massive target prepared in a spatial superposition (gravitational
cat state). Starting from the canonical formulation of general
relativity, we show that the problem admits a complete description
within non-relativistic quantum mechanics in the Newtonian regime.
We identify modifications of Rutherford scattering that encode
the quantum coherence of the target in the energy-resolved
differential cross-section. The resulting interference patterns
differ qualitatively from those predicted by semiclassical-gravity
theories and are  suppressed upon integration over the
outgoing energy. Hence, energy-resolved scattering provides a
means of discriminating between competing descriptions of the
coupling of quantum matter to gravity.
\end{abstract}

\section{Introduction}

The possibility of preparing massive objects in spatial quantum
superpositions raises fundamental questions about the interface
between quantum theory and gravitation. Such states may
give rise to superpositions of macroscopically distinct
configurations of the gravitational field, and are commonly referred
to as gravitational cat states \cite{AnHu15} (gravcats for short). They have motivated
proposals for probing quantum fluctuations of the gravitational
force \cite{DAH16,CBPU19} and for identifying  
quantum aspects of gravitational interactions, such as
  entanglement generation \cite{Bose17,MarVed17},
Rabi oscillations \cite{AnHu20}, 
measurement-induced disturbances \cite{Hanif}, violations of Leggett-Garg inequalities \cite{MNY22}, and quantum memory effects \cite{BKP26}
---see also Ref. \cite{CST19} for a review.

In this paper, we study the scattering of a particle by a
massive target prepared in a spatial superposition. Since
each branch of the superposition corresponds to a different
spacetime geometry, this process can be viewed as scattering
on a quantum superposition of spacetimes \cite{ChRo19,FAZM23}.
This raises the question of how quantum particles propagate
when the spacetime geometry, and hence the causal structure
and temporal ordering of events, are not definite
\cite{Pen96, MDG16, Zych19,Ana26}.

However, in the Newtonian regime, the problem admits a much
simpler description. As is evident from the canonical formulation
of general relativity \cite{ADM1,ALS}, the true degrees of freedom
of the gravitational field decouple, and the gravitational
interaction is determined entirely by the matter degrees of
freedom through the gravitational constraints. In the ADM gauge,
the resulting quantum theory is described by the standard
many-body Schr\"odinger equation with Newtonian pair potentials.
Thus, scattering by a gravitational cat can be studied within
conventional non-relativistic quantum mechanics, without explicit
reference to superpositions of spacetime geometries.

Related scattering problems have been considered in the
context of Bose--Einstein condensates \cite{LiPe05},
interference transfer from spatially delocalized quantum
targets \cite{RNJF06}, and gravitational scattering of
 massless scalar particles \cite{Ligez23}. 

Here, we investigate how the Rutherford scattering formula is modified
when the target is prepared in a gravitational cat state.
We find that the energy-resolved differential cross-section
exhibits interference effects that depend strongly on the
orientation of the cat relative to the momentum transfer.
These effects persist even for negligible overlap between the
branches of the superposition, but disappear for the corresponding
statistical mixture. They are also strongly suppressed upon
integration over the energy transfer. Hence, energy-resolved
measurements provide access to the quantum coherence of the
gravitating source without requiring direct measurements on
the source itself.

We compare these results with the expected predictions of
Newton--Schr\"odinger-type theories \cite{GiGr12,AnHu14,BGDB14},
which treat gravity as a classical field sourced by the
expectation value of the mass density operator.
The two descriptions lead to qualitatively different
scattering patterns, with differences of order unity in
appropriate scattering channels. Energy-resolved scattering
thus provides a means of discriminating between the standard
quantum treatment of gravitational interactions, theories based
on the expectation-value prescription for gravitational sources,
and theories predicting a fundamental loss of coherence for
mass-density superpositions.

The paper is organized as follows. In Sec. 2, we derive the
non-relativistic quantum Hamiltonian from the canonical formulation
of general relativity. In Sec. 3, we develop the scattering theory
for gravitational cat states, compare the semiclassical and full
quantum predictions, and analyze the resulting interference patterns.
In Sec. 4, we explain how our results can be employed to probe
quantum effects in gravity, and in Sec. 5 we discuss their
broader implications and future directions.

\section{From general relativity to the Newtonian quantum Hamiltonian}

Although the scattering problem studied here can be formulated
entirely within non-relativistic quantum mechanics, it is important
to establish how this description is embedded in general relativity.
From a spacetime perspective, a gravitational cat state involves
a superposition of distinct spacetime geometries. We explain how this
picture emerges from the canonical formulation of general relativity
and how, in the Newtonian limit, the geometry is determined entirely
by the matter degrees of freedom. Our analysis follows
Ref. \cite{ALS}.

We start with the action
\begin{equation}
S[g,q]=\frac{1}{\kappa}\int d^4x\,\sqrt{-g}\,R
+S_{\rm mat}[g,q],
\qquad \kappa=16\pi G.
\end{equation}
The $3+1$ decomposition of the spacetime metric,
\begin{equation}
ds^2=(-N^2+N_iN^i)dt^2+2N_i\,dx^i dt+h_{ij}dx^i dx^j,
\end{equation}
leads to the canonical variables $(h_{ij},\pi^{ij};q_a,p^a)$
and to the bulk Hamiltonian
\begin{equation}
H[N,N^i]=\int d^3x\,
\left[N\mathcal{H}+N^i\mathcal{H}_i\right],
\end{equation}
supplemented by the appropriate boundary term. The lapse $N$
and shift $N^i$ are Lagrange multipliers, enforcing the
Hamiltonian and momentum constraints that generate spacetime
deformations.

Expanding around Minkowski spacetime,
$h_{ij}=\delta_{ij}+\gamma_{ij}$, the linearised constraints read
\begin{align}
\mathcal{C}&=\kappa^{-1}
\left(\nabla^2\gamma-\partial_i\partial_j\gamma^{ij}\right)
+\mathcal{E}=0,\\
\mathcal{C}^i&=-2\partial_j\pi^{ji}+\mathcal{P}^i=0,
\end{align}
where $\mathcal{E}$ and $\mathcal{P}^i$ are the matter energy
and momentum densities, respectively. In Fourier space, we
decompose the metric perturbation as
\begin{equation}
\gamma_{ij}=-i\kappa(k_i\chi_j+k_j\chi_i)
+\sqrt{2\kappa}\,w_{ij}+\frac12\phi\,\Pi_{ij},
\end{equation}
where $\Pi_{ij}=\delta_{ij}-k_i k_j/|{\bf k}|^2$ and $w_{ij}$
is transverse and traceless. The variables $w_{ij}$ and their
conjugate momenta describe the true gravitational degrees of
freedom, whereas $\chi_i$ and $\tau=-\kappa\nabla^{-2}\pi_\phi$
parametrise spatial deformations and changes of foliation,
respectively.

Solving the constraints, we express weak gravity coupled to
matter as a parameterised field theory, with constraints of
the form
\begin{equation}
\pi_\tau+\mathcal{G}^0=0,\qquad
\pi_\chi^i+\mathcal{G}^i=0.
\end{equation}
The ADM gauge, $\tau=t$ and $\chi_i=0$, deparameterises the
theory, yielding the reduced Hamiltonian
\begin{equation}
H_{\rm ADM}=\int d^3x\,
\left[\mathcal{E}+\mathcal{H}_{\rm gsi}
+\mathcal{H}_{\rm GW}\right],
\end{equation}
where $\mathcal{H}_{\rm gsi}$ describes the gravitational
self-interaction of matter and $\mathcal{H}_{\rm GW}$ the
gravitational waves and their coupling to matter.

In the Newtonian regime, gravitational radiation and the
contributions of matter stresses and momentum densities to
the interaction can be neglected. The scalar constraint yields
\begin{equation}
\phi({\bf x})=-\kappa\nabla^{-2}\mathcal{E}({\bf x})
=4G\int d^3x'\,
\frac{\mathcal{E}({\bf x}')}{|{\bf x}-{\bf x}'|},
\end{equation}
and the reduced Hamiltonian becomes
\begin{equation}
H_{\rm N}=\int d^3x\,\mathcal{E}({\bf x})
-\frac{G}{2}\int d^3x\,d^3x'\,
\frac{\rho({\bf x})\rho({\bf x}')}{|{\bf x}-{\bf x}'|},
\end{equation}
where $\rho$ is the matter mass density. For non-relativistic
point particles,
\begin{equation}
\mathcal{E}({\bf x})=
\sum_a\left(m_a+\frac{{\bf p}_a^2}{2m_a}\right)
\delta^{(3)}({\bf x}-{\bf x}_a),
\qquad
\rho({\bf x})=\sum_a m_a\delta^{(3)}({\bf x}-{\bf x}_a).
\end{equation}
Discarding the constant rest energies and the divergent
self-energy terms, canonical quantisation yields the
many-body Schr\"odinger Hamiltonian
\begin{equation}
\hat H_{\rm NR}
=-\sum_a\frac{\hbar^2}{2m_a}\nabla_a^2
-\sum_{a<b}\frac{Gm_am_b}{|{\bf x}_a-{\bf x}_b|}.
\end{equation}

Thus, the Newtonian pair potential originates from the
constrained sector of general relativity. In the Newtonian
limit, the quantum superpositions of mass configurations
generate superpositions of geometries through the gravitational constraints.

 \section{The cross-section for gravcat scattering}
 We will consider the scattering of two particles interacting through gravitational interactions when one of them has been prepared in a cat state.

 Let the masses of the two particles be $m_1$ and $m_2$, position vectors ${\bf x}_1$ and ${\bf x}_2$, and momenta ${\bf p}_1$ and ${\bf p}_2$. We define the center-of-mass vector ${\bf R} = (m_1{\bf x}_1 + m_2 {\bf x}_2)/(m_1+m_2)$ and the relative position vector ${\bf r} = {\bf x}_1 - {\bf x}_2$, and we write the associated conjugate momenta as ${\bf P}$ and ${\bf k}$, respectively. We denote the total mass $M = m_1+m_2$ and the reduced mass $m_r = m_1m_2/M$.

 Let $\hat{H}_0 = \frac{1}{2M}\hat{\bf P}^2 + \frac{1}{2m_r} \hat{\bf k}^2$ be the free Hamiltonian, and $\hat{H} = \hat{H}_0 + V(\hat{\bf r})$ the total Hamiltonian. Since the interaction potential depends only on the relative
coordinates, the scattering operator factorizes as
\begin{equation}
\hat S_{\rm tot}=\hat I\otimes\hat S,
\end{equation}
where $\hat S$ is the scattering matrix for the relative
degrees of freedom.\\

%For the scattering of a non-relativistic particle of mass $m$ on a background  potential $\phi({\bf x})$, the S-matrix reads
%\bey
%S_{\bf k'k} = \delta_{\bf k'k} +  \frac{i}{2\pi m} \delta(E_{\bf k} - E_{\bf k'}) f({\bf k'}, {\bf k}),
%\eey
%where $E_{\bf k} = \frac{{\bf k}^2}{2m}$ and $f_{\bf k'k}$ is the scattering amplitude.

\subsection{A semi-classical Born approximation}

In the Born approximation, the scattering amplitude depends only on the momentum transfer ${\bf q} = {\bf p}'- {\bf p}$ and is a linear functional of the potential $v({\bf x})$
\bey
f({\bf q}) = -\frac{m_1}{2\pi} \int d^3 x e^{-i {\bf q} \cdot {\bf x}} V({\bf x}). \label{phiborn}
\eey

Suppose now that the target particle (particle 2) is much heavier than the other, so that the lab frame where particle 2 is at rest coincides with the center of mass frame. Then, a superposition of particle 2 is equivalent to a superposition of the center of mass.

In this approximation, we  assume that the potential is generated by a   mass distribution in a superposition state $|\Psi\rangle = \frac{1}{\sqrt{2(1 + c_{ov})}}(|\nu_+\rangle + |\nu_-\rangle)$, where $|\nu_{\pm}\rangle$ are states sharply peaked around particle-number distributions $\nu_{\pm}({\bf x})$. We also defined $c_{ov} = \mbox{Re}\langle \nu_+|\nu_-\rangle$.  For concreteness, we will assume $\nu_{\pm}({\bf x}) = \nu_0({\bf x}\pm {\bf L})$ for a  distribution  $\nu_0({\bf x})$ peaked around ${\bf x} = 0$. 

Let $\hat{\nu}(x)$ be the particle-density operator, and $\hat\mu({\bf x}) = m_2 \hat\nu({\bf x})$ the associated mass density operator. Then,
\bey
\langle \hat{\mu}({\bf x})\rangle = \frac{m_2}{2(1 + c_{ov})}[\nu_{+}({\bf x})+ \nu_-({\bf x}) + 2 \nu_{ov}({\bf x})], \label{muapp}
\eey
where $\nu_{ov}({\bf x}) =  \mbox{Re} \langle \nu_+|\hat{\nu}({\bf x})|{\nu}_-\rangle$. By the Cauchy-Schwarz inequality $|\nu_{ov}({\bf x})|^2 \leq \nu_+({\bf x}) \nu_-({\bf x}) $, so it vanishes when the two distributions are not overlapping. In this regime, we expect that $c_{ov} \simeq 0$.

Then, treating the expectation value $\langle \hat{\mu}({\bf x})\rangle$
as a classical source, we obtain the  potential
\bey
V({\bf x}) = \frac{1}{2} \left[V_0({\bf x}+ {\bf L}) +  V_0({\bf x} - {\bf L})\right],
\eey
 where
\bey
V_0({\bf x}) = -G m_1m_2\int d^3x' \frac{\nu_0({\bf x}')}{|{\bf x} - {\bf x'}|}.
\eey

Then,  the scattering amplitude becomes 
\bey
f({\bf q}) =  \cos({\bf q}\cdot {\bf L}) f_0({\bf q}),
\eey
where $f_0({\bf q})$ is the scattering amplitude  (\ref{phiborn}) for $V({\bf x}) = V_0({\bf x})$.

Hence, the differential scattering cross-section is simply
\bey
\frac{d\sigma_{\bf L}}{d \Omega} = \frac{d\sigma_0}{d \Omega}  \cos^2({\bf q} \cdot {\bf L}),
\eey
 where \(\frac{d\sigma_0}{d \Omega}\) is the cross-section for ${\bf L} = 0$. 
 
For a Gaussian $\nu_0({\bf x}) = (\pi \sigma^2)^{-3/2}\exp[-\frac{{\bf x}^2}{\sigma^2}]$, 
\bey
V_0({\bf x}) = - \frac{Gm_1m_2}{r} \mbox{erf}(r/\sigma),
\eey
coinciding with the Newtonian potential for $r >> \sigma$. Hence, at the limit $\sigma\rightarrow 0$, $\frac{d\sigma_0}{d \Omega}$ is given by the Rutherford formula,
\bey
\frac{d\sigma_0}{d \Omega} = \frac{4G^2 m_1^4 m_2^2}{q^4}.
\eey
A cat state therefore produces  an oscillating form factor 
\bey
F({\bf q}) =  \cos^2({\bf q} \cdot {\bf L}),
\eey
multiplying the Rutherford cross-section for gravity.

The key approximation in this derivation is the use of the expectation value $\langle \hat{\mu}({\bf x})\rangle$ as a source of the potential. This approximation is only justified in many-body systems at the large $N$ limit, it essentially coincides with the Hartree approximation \cite{AnHu14}. It does not apply to an individual particle, where fluctuations of the mass density are of the same order of magnitude as the mean \cite{AnHu15}. This is why it leads to a potential that is indistinguishable from that generated by two coexisting classical sources. 

Interestingly, the substitution of the mass density operator with the expectation of mass density is the hallmark of the Moller-Rosenfeld theory \cite{Mol62, Ros63, Page81}, in which gravity is classical and interacts with quantum matter. In the non-relativistic limit, this theory yields the Newton-Schr\"odinger equation. We expect that the semiclassical result derived here with minimal assumptions also applies to particle scattering via this equation.

\subsection{A full quantum treatment}
For any initial state $|\Psi_0\rangle$ of the two-particle system, the probability density $W(\mbf P,\mbf k)$ for a final center-of-mass momentum $\mbf P$ and final relative momentum $\mbf k$ is
\bey
W(\mbf P,\mbf k) = \left| \langle \mbf P,\mbf k|\hat{I} \otimes \hat{S}|\Psi_0\rangle\right|^2.
\eey
The key point is that the initial state is factorized in the individual particle basis, but entangled in the basis defined by the center of mass and the relative degrees of freedom. In the position basis,
\bey
\Psi_{0}(\mbf x_1, \mbf x_2) =\psi_0(\mbf x_1)\frac{
		u\left(\mbf x_2 - \mbf L\right)
		+ u\left(\mbf x_2+ \mathbf{L} \right)
	}{\sqrt{2(1+C_{ov})}},
\eey
where $\psi_0$ is the initial state of the scattered particle, $u$ is a wave function with  zero mean position and momentum, and 
$$C_{ov} = \mbox{Re} \int d^3x \, u^*\left(\mbf x_ - \mbf L\right)u\left(\mbf x_ + \mbf L\right).
$$

Then,   $W(\mbf P,\mbf k) = \|{\cal A}(\mbf P,\mbf k)\|^2$, expressed in terms of the amplitude
 
\begin{equation}
	{\cal A}(\mbf P,\mbf k) =  \sqrt{\frac{2}{1+C_{ov}}}\int d^3k'  S\left(\mbf k,\mbf k'\right)\tilde\psi_0\left(\frac{m_1}{M}\mbf P + \mbf k'\right)\tilde u \left(\frac{m_2}{M}\mbf P - \mbf  k'\right) \cos\left[\left(\frac{m_2}{M}\mbf P-\mbf k' \right)\cdot \mbf L\right]
\end{equation}

Standard scattering theory assumes that the spread of the incoming particle is much larger than the size of the target. We can then use a momentum eigenstate $|\bf p_0\rangle$ for $|\psi_0\rangle$, where ${\bf p}_0 = p_0 {\bf n}_0$ with ${\bf n}_0$ the direction of incoming particles. We obtain

\begin{equation}
	{\cal A}(\mbf P,\mbf k)  = \sqrt{\frac{2}{1+C_{ov}}} S\left(\mbf k,\mbf p_0 - \frac{m_1}{M}\mbf P\right)\tilde u \left(\mbf P - \mbf  p_0\right) \cos\left[\left(\mbf P - \mbf  p_0\right)\cdot \mbf L\right].
\end{equation}
It follows that 
\begin{equation}
	W(\mbf P,\mbf k) = \frac{2}{1+C_{ov}}|S(\mbf k,\mbf p_0 - \frac{m_1}{M}\mbf P)|^2|\tilde u(\mbf P-\mbf p_0)|^2\cos^2\left[(\mbf P - \mbf p_0)\cdot\mbf L\right]
\end{equation}
It is important to note the presence of the cosine-squared factor as a direct consequence of the interference between the two branches which would otherwise be absent, as it's obvious in the case of a statistical mixture. We considered a set-up in which we measure only the scattered particle---we need to integrate the momentum ${\bf p}_2$ of the second particle, to obtain the marginal probability 

\begin{equation}
	W_1(\mbf p_1) =\int d^3p_2 \; W\left({\mbf p}_1 + {\mbf p}_2,\frac{m_2\mbf p_1 - m_1\mbf p_2}{M}\right).
\end{equation}
%where
%\begin{equation}
	%\mbf P = \mbf p_1 + \mbf p_2,\,\,\, \mbf k = %%\frac{m_2\mbf p_1 - m_1\mbf p_2}{M} = \mbf p_1 - \frac{m_1}{M}\mbf P
%\end{equation}
Switching to variables  \((\mbf p_1, \mbf P)\), we obtain
\begin{equation}
	W(\mbf p_1) = \frac{2}{1+C_{ov}}\int d^3P|S\left(\mbf p_1 - \frac{m_1}{M}\mbf P,\mbf p_0 - \frac{m_1}{M}\mbf P\right)|^2|\tilde u(\mbf P-\mbf p_0)|^2\cos^2\left[(\mbf P - \mbf p_0)\cdot\mbf L\right]
\end{equation}
%In other words
%\begin{equation}
	%W(\mbf p_1) = \frac{2}{1+C_{ov}}\langle|S\left(\mbf p_1 - \frac{m_1}{M}\mbf q_1 - \frac{m_1}{M}\mbf K,\frac{m_2}{M}\mbf q_1 - \frac{m_1}{M}\mbf K\right)|^2\cos^2\left[\mbf K\cdot\mbf L\right]\rangle_{|\tilde \phi|^2}
%\end{equation}
%where \(\mbf K = \mbf P - \mbf q_1\)

We use the S-matrix formula  \cite{Sakurai}
\begin{equation}
	|S_{\mbf p' \mbf p}|^2 = \tau \; 2 \pi \;  \delta(E_{\mbf p'} - E_{\mbf p})\,|T_{\bf p'p}|^2,
\end{equation}
where $\tau$ is the duration of the interaction, and $T_{\bf p'p}$ is the transition operator.

In two cases, $|T_{\bf p'p}|^2$ can be expressed as a function $T(q)$, where ${\bf q} = {\bf p}_1 - {\bf p}_0$ is the momentum transfer of the incoming particle. The first case is the Newton-Coulomb potential $V(r) = - g/r$, of direct relevance here for $g = Gm_1m_2$, in which case
\bey
T(q) = \frac{1}{4\pi^4} \frac{g^2}{q^4}.
\eey
The second case is the high energy limit for short-range potential ($p_0\rightarrow \infty$ with $\bf q$ fixed), which is accurately described by the Born approximation. 

To implement the integral over the delta function, we split ${\bf P} = P_{\parallel} \frac{\bf q}{q} + \mbf P_{\perp}  $, with respect to the $\mbf q$ direction, with $ P_{\parallel} = {\bf P} \cdot {\bf q}/q $.

Then, the delta function fixes the value of $P_{\parallel}$
\begin{equation}
	P_{\parallel} = \frac{M\Delta E}{q},
\end{equation}
where $\Delta E = \frac{p_1^2}{2m_1} - \frac{p_0^2}{2m_1}$ is the energy transfer of the incoming particle. 

%We note that ${\bf p}_1$ depends only on the scattering direction ${\bf n}$: conservation of energy yields $p_1 = p_0 \beta(\theta)$, where $\theta$ is the scattering angle ${\bf n}\cdot {\bf n}_0$: 
%\bey
%\beta (\theta) =  \sqrt{1 + \lambda^2 \cos^2\theta}-\lambda \cos \theta;
%\eey
%we wrote $\lambda = m_1/M$.

Hence, we obtain
\bey
\frac{W({\bf p}_1)}{\tau} = \frac{2 \pi m_2}{q} T(q) F({\bf q}),
\eey 
expressed in terms of the form-factor
\bey
F({\bf q}) = \frac{2}{1+C_{ov}} \int d^2P_{\perp} \left|\tilde u\left[{\mbf P}_{\perp} - \left({\bf p}_0 - \frac{M\Delta E}{q^2} {\bf q}\right)\right]\right|^2 \cos^2 \left[\left({\mbf P}_{\perp} - \left({\bf p}_0 - \frac{M\Delta E}{q^2} {\bf q}\right)\right)\cdot \mbf L\right].
\eey

The form factor is uniquely specified by the function $u(\mbf x)$. For a Gaussian with spread $s$,
$ u(\mbf x) = (2\pi s^2)^{-3/4} \exp\left(-\frac{{\bf x}^2}{4s^2}\right)$,  
we find 
\bey
F({\bf q}) = \frac{2}{1+C_{ov}} \sqrt{\frac{s^2}{2\pi}}e^{- 2s^2K^2} \left[1 + e^{- \frac{L_{\perp}^2}{2 s^2}} \cos(2KL_{\parallel})\right], \label{fq}
\eey
where we split ${\bf L} = L_{\parallel} \frac{\bf q}{q} + {\bf L}_{\perp}$ with respect to the direction of ${\bf q}$. We also wrote
\bey
K = \frac{{\bf p}_0\cdot {\bf q} - M \Delta E }{q}.
\eey

%Then
%\begin{equation}
%	W(\mbf p_1) = \frac{Ta_G^2m_2}{(1+C_{ov})\pi^3|\mbf p_1 - \mbf q_1|^5}\int d^2P|\tilde \phi(\mbf P_{\perp} + P_{\parallel}\hat K_\parallel-\mbf q_1)|^2\cos^2\left[(\mbf P_{\perp} + P_{\parallel}\hat K_\parallel - \mbf q_1)\cdot\mbf L\right]
%\end{equation}
%To compute the integral we also assume that the wavefunction of particle 2 is a normalized Gaussian wavepacket in position space i.e.
 
%Then it is a simple matter to find that 
%\begin{align}
	%W(\mathbf{p}_1)
	%=\frac{Ta_G^2m_2}{(1+C_{ov})\pi^3K^5}
	%\frac{\sigma_2}{\sqrt{2\pi}}e^{-2\sigma_2(Q_{||}^*)^2}\left[
	%1+
	%e^{-\frac{L_{\perp}^2}{2\sigma_2^2}}
	%\cos\left(2
	%Q_{\parallel}^{*}L_{\parallel}
%	\right)
%	\right].
%\end{align}
%Here
%\begin{equation}
	%K=|\mathbf{p}_1-\mathbf{q}_1|,
	%\qquad
	%Q_{\parallel}^{*}
	%=
	%\frac{K}{2}
	%+
	%\frac{m_2}{2m_1}
	%\frac{p_1^2-q_1^2}{K}.
%\end{equation}

The probability density $W({\bf p}_1)$ is straightforwardly expressed as a function of the outgoing vector ${\bf n}$ and the energy 
transfer $\Delta E$. It is therefore proportional to the double differential scattering cross-section 
$$
\frac{d^2\sigma_{\bf L}}{d\Omega d \Delta E}({\bf n}, \Delta E),
$$
commonly employed for inelastic scattering \cite{Schwabl}. 

The ratio 
$$
{\cal R}({\bf n}, \Delta E) =  \frac{d^2\sigma_{\bf L}}{d\Omega d \Delta E}({\bf n}, \Delta E)\Big/ \frac{d^2\sigma_{0}}{d\Omega d \Delta E}({\bf n}, \Delta E)
$$
between the cross-sections  for finite ${\bf L}$ and ${\bf L} = 0$ coincides with the ratio of the form-factors,

\begin{align}
	{\cal R}({\bf n}, \Delta E ) = \frac{F_{\bf L}(\mbf q)}{F_{0}(\mbf q)} = \frac{1 + e^{- \frac{L_{\perp}^2}{2 s^2}} \cos(2KL_{\parallel})}{1+e^{- \frac{L^2}{2 s^2}}}.\label{ratio}
\end{align}
Two features are immediately apparent from this expression.
First, the ratio exhibits oscillations with incoming momentum
even for negligible overlap between the wave packets, whenever
the momentum transfer is parallel to the axis of the gravcat
($L_\perp=0$). Second, for $K=0$ and $L_\parallel\neq 0$,
${\cal R}>1$, i.e., the superposition enhances scattering.
For $K=0$ and $L_\perp=0$, the enhancement approaches a factor
of two as $L/s$ increases.

Energy-resolved measurements of the scattered particle allow us
to probe the quantum coherence of the target and thereby to
distinguish a gravitational cat state from the corresponding
statistical mixture. However, integration over the energy
transfer $\Delta E$ strongly suppresses the oscillatory term
in Eq. (\ref{fq}). 
Hence, the energy-integrated differential
cross-section
\begin{equation}
\frac{d\sigma_{\bf L}}{d\Omega}
=\int d(\Delta E)\,
\frac{d^2\sigma_{\bf L}}{d\Omega\,d\Delta E}
\end{equation}
is too coarse-grained an observable to reveal the coherence
effects identified here.

This conclusion 
is consistent with the analysis of Ref. \cite{Ligez23}, which studies the
relativistic scattering of a massless scalar particle by a mass
in a spatial superposition and finds strongly suppressed
interference effects in the energy-integrated cross-section.

The physical origin of this effect is that energy conservation
selects a component of the initial momentum of the target along
the momentum transfer. Energy-resolved scattering thus probes
the marginal momentum distribution of the target, in which
the coherence between the two spatially separated branches
is encoded. Integration over the outgoing energy largely eliminates this information.

To see this,  let $\rho_{\bf L}({\bf Q})$ be the initial momentum
probability density of the target. Energy conservation implies
$m_2\Delta E={\bf Q}\cdot{\bf q}-q^2/2$. Introducing
$\varepsilon=m_2\Delta E$ and taking the limit
$m_2\rightarrow\infty$ at fixed $\varepsilon$, we have
${\bf q}\rightarrow{\bf q}_0=p_0({\bf n}-{\bf n}_0)$, independent of $\Delta E$.
Hence, the energy-integrated cross-section is proportional to
\[
T(q_0)\int d^3Q\,\rho_{\bf L}({\bf Q})
\int d\varepsilon\,
\delta(\varepsilon-{\bf Q}\cdot{\bf q}_0+q_0^2/2)
=T(q_0),
\]
where we used the fact that the integral over $\varepsilon$
equals unity and the normalization of $\rho_{\bf L}$.
To leading order in the heavy-target approximation, the
energy-integrated cross-section is independent of the
quantum state of the target.

\subsection{The elastic scattering channel}
Next, we concentrate on the elastic scattering channel, $\Delta E = 0$, for an ultra-heavy target ($m_1/m_2 << 1$) which is particularly useful for identifying the observational implications of a gravitational cat state. 

We write
\bey
{\bf n}_0 = (0, 0, 1), \; \; {\bf n} = (\sin \theta \cos \phi, \sin \theta \sin \phi, \cos \theta), \;\; {\bf L} = L(\sin \chi, 0, \cos \chi),
\eey
using the standard spherical coordinates $\theta$ and $\phi$ and the angle $\chi$ between ${\bf L}$ and ${\bf n}_0$. 

In the regime of interest, $p_1 = p_0$,   $q = 2 p_0 \sin\frac{\theta}{2}$, and $K = -\frac{1}{2}q$. Then,  
\bey
{\cal R}(\theta, \phi) = \frac{1 + e^{- \frac{L^2}{2 s^2}(1-\eta^2)} \cos(2p_0L \eta\sin\frac{\theta}{2})}{1+e^{- \frac{L^2}{2 s^2}}}, \;\; \eta(\theta, \phi) = \cos\frac{\theta}{2}\sin \chi \cos \phi - \sin \frac{\theta}{2}\cos \chi.
\eey
 For small cats or low momenta, where $p_0L <<1$, ${\cal R}(\theta, \phi)$ becomes independent of $p_0$. For fixed scattering angle $\theta$, it  exhibits peaks at $\phi = 0, \pi$, where $|\eta|$ is maximized. The same behavior is observed for forward scattering, $\theta \simeq 0$. 
 
\begin{figure}[H]
    \centering
    \includegraphics[width=\linewidth]{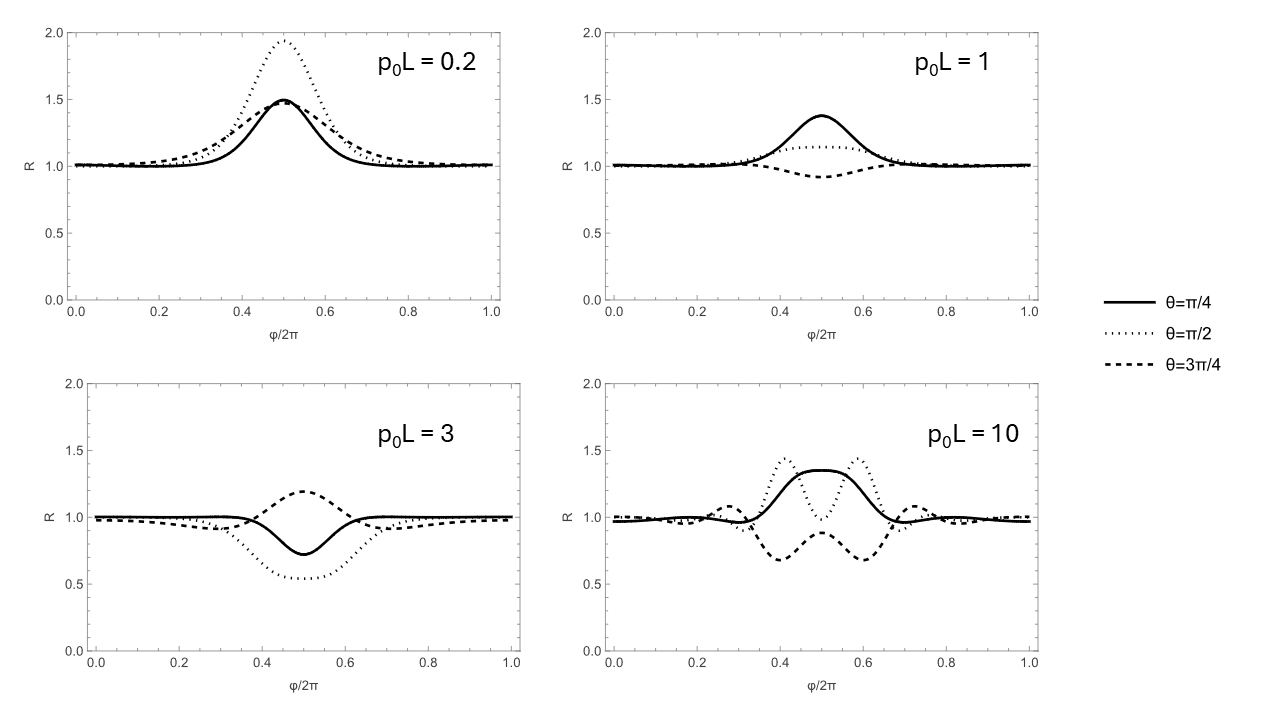}
    \caption{Plot of ${\cal R}(\theta, \phi)$ as a function of $\phi$ for different   values of $\theta$ and $p_0 L$. In all plots, $L/s = 3$, $\chi = \pi/4$, and $\Delta E = 0$. }
    \label{plotR}
\end{figure}

 In contrast, for total reflection, $\theta = \pi$, ${\cal R}(\pi, \phi)$ is independent of $\phi$, and  exhibits strong interference oscillations with momentum
 \bey
{\cal R}(\pi, \phi) = \frac{1 + e^{- \frac{L^2\sin^2\chi}{2 s^2}} \cos(2p_0L \cos\chi)}{1+e^{- \frac{L^2}{2 s^2}}}.
 \eey
The strongest interference oscillations appear at directions where $|\eta(\theta, \phi)| = 1$. This occurs for $\phi = 0, \pi$ and $\theta = |\pi - 2 \chi|$. In these directions,
\bey
{\cal R}= \frac{2}{1 + e^{- \frac{L^2}{2 s^2}}}\cos^2\left(p_0L\cos \chi\right).
\eey
 In Fig. \ref{plotR}, we plot ${\cal R}$ for intermediate values of $\theta$.
The strongest deviations from unity occur typically for $0.8\pi \lesssim \phi \lesssim 1.2\pi$, that is, when the momentum transfer is nearly parallel to the axis of the cat state.

The most favorable regime for observing oscillations with
incoming momentum in the zero-energy-transfer channel corresponds
to $p_0L$ of order unity. For $p_0L\ll 1$, the interference phase
is small, whereas for $p_0L\gg 1$, the oscillations become
increasingly rapid. Resolving these oscillations requires an
incoming momentum uncertainty $\Delta p$ such that
$\Delta p L\ll 1$. For $p_0L\sim 1$, this condition is satisfied
whenever the relative momentum uncertainty $\Delta p/p_0$
is small.

An additional requirement arises from the finite resolution
$\delta E$ in the energy transfer. In the heavy-target
approximation, the interference pattern is preserved provided that
\begin{equation}
\frac{2m_2|L_\parallel|\delta E}{q}\ll 1.
\end{equation}
Hence, while a large target mass simplifies the scattering
kinematics, it also imposes more stringent requirements on
energy resolution.

\begin{figure}[H]
    \centering
    \includegraphics[width=0.7\linewidth]{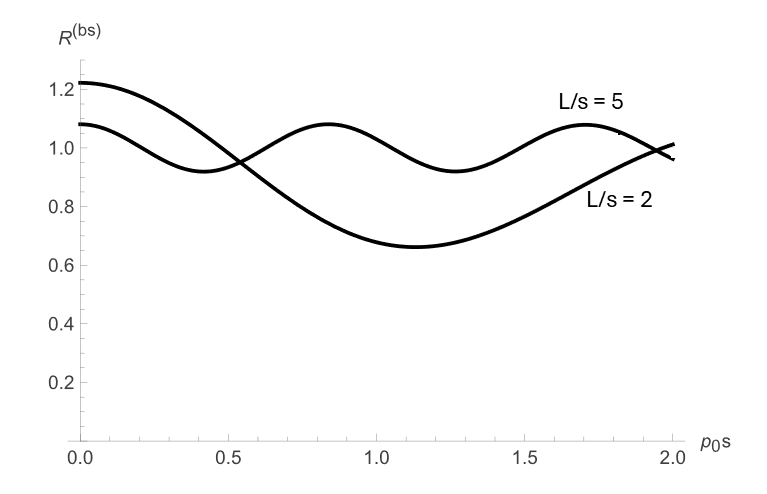}
    \caption{Plot of ${\cal R}^{(bs)}$ in the elastic scattering channel as a function of $p_0s$ for different   values of   $L/s $ and $\chi = \pi/4$. A larger cat state creates faster oscillations with incoming momentum $p_0$, but with smaller deviations from unity.}
    \label{plotbs}
\end{figure}

The total cross-section in Rutherford scattering is dominated by the divergence of the differential cross-section at $\theta = 0$. However, in the case of cat scattering, quantum phenomena are particularly strong in back-scattering, i.e., for $\theta \in [\frac{\pi}{2}, \pi)$. 
Thus, to separate the regime where the quantum coherence effects are strongest, we employ the back-scattering cross-section 
\bey
\frac{d\sigma^{(bs)}_{\bf L}}{d\Delta E} =  \int_{\pi/2}^{\pi} d \theta \sin \theta \int_0^{2\pi} d\phi  \frac{d^2\sigma_{\bf L}}{d\Omega\,d\Delta E} .
\eey
In Fig. \ref{plotbs}, we plot the ratio 
$$
{\cal R}^{(bs)} = \frac{d\sigma^{(bs)}_{\bf L}}{d\Delta E} \Big/\frac{d\sigma^{(bs)}_0}{d\Delta E}
$$
as a function of $p_0s$ in the elastic-scattering channel. The back-scattering cross-section oscillates significantly with respect to incoming momentum. Both the period and the amplitude of the oscillations decrease with $L$.

\section{Gravcat scattering as a discriminator between theories of gravity}

The semiclassical and full quantum treatments predict
qualitatively different scattering patterns. To appreciate
the difference, consider a cat state with negligible overlap
between its branches ($L \gg s$). For zero energy transfer
and momentum transfer parallel to ${\bf L}$, the two
approaches yield, respectively,
\begin{align}
{\cal R}_{\rm SC}({\bf q}) &= \cos^2({\bf q}\cdot{\bf L}),\\
{\cal R}_{\rm Q}({\bf q}) &= 2\cos^2\left(
\frac{{\bf q}\cdot{\bf L}}{2}\right).
\end{align}
Here, each ratio refers to the corresponding scattering
probability for $L=0$. The period of the quantum oscillations
is twice that of the semiclassical ones. Moreover, while the
presence of the cat can only suppress scattering in the
semiclassical approximation, in the full quantum treatment
it can also enhance scattering by a factor of up to two.
A further difference is that quantum interference is
exponentially suppressed by the transverse component of
${\bf L}$ relative to the momentum transfer, whereas no such
suppression arises in the semiclassical treatment.

The distinction between the two descriptions persists
even in the absence of energy resolution. Integration over
the energy transfer suppresses the interference effects in
the full quantum treatment, yielding ${\cal R}_{\rm Q}\simeq 1$
in the heavy-target approximation. In contrast, the
semiclassical interference pattern remains unchanged,
since scattering by the static mean gravitational potential
involves no energy transfer.

Energy resolution is, however, essential for distinguishing
a coherent superposition from the corresponding statistical
mixture. Consider the state
\begin{equation}
\hat{\rho}_{\rm mix}=\frac{1}{2}
\left(|\phi_+\rangle\langle\phi_+|
+|\phi_-\rangle\langle\phi_-|\right).
\end{equation}
Since the two wave packets differ only by a spatial
translation, the momentum distribution of the mixture
coincides with that of a single wave packet. As a result,
${\cal R}=1$ in all energy and momentum channels,
irrespective of the magnitude and orientation of ${\bf L}$.
Hence, while energy-integrated scattering probabilities
are practically identical for a coherent superposition
and a statistical mixture, the corresponding energy-resolved
probabilities can differ by factors of order unity.

Consequently, theories of fundamental or gravitational
decoherence that destroy coherence between the two branches
\cite{Diosi1,Pen96,BGU17,AnHu22}, without significantly
modifying the individual wave packets or the scattering
dynamics, predict ${\cal R}\simeq 1$ even for energy-resolved
measurements, irrespective of the protocol employed to
prepare the cat state. Thus, energy-resolved scattering
provides a means of discriminating between three classes
of theories of gravitational interactions, without
requiring direct measurements on the gravitating source.

\section{Conclusions}

We presented a quantum mechanical description of scattering
by gravitational cat states in the Newtonian regime. We explained
why the standard potential description is a direct consequence
of the canonical formulation of general relativity, modulo a
choice of gauge. We expect this choice to be largely irrelevant
to an S-matrix description, provided that admissible gauge
transformations preserve the asymptotic reference frame.

The connection with general relativity implies that scattering
by a gravitational cat state, even if analyzed within non-relativistic quantum mechanics, could be interpreted as
propagation of a quantum test particle on a quantum superposition
of spacetimes. This is possible because, in the Newtonian limit,
no independent gravitational degrees of freedom enter
the description, and such superpositions are fully
accounted for by the quantum state of matter. In particular, there is no need to invoke
superpositions of geodesics associated with different spacetime
geometries: the scattered particle is itself a quantum system,
whose propagation is described in terms of probability amplitudes
rather than trajectories.

Our results establish sharp distinctions between the standard
quantum description of gravitational interactions and theories
in which gravity is sourced by the expectation value of the
mass density operator. The two descriptions remain distinguishable even in
energy-integrated scattering measurements.

Energy-resolved scattering also distinguishes a coherent
superposition of spatially separated mass configurations from
the corresponding statistical mixture, even when their mean
mass distributions are practically identical. The interference
effects are strongly suppressed upon integration over the
outgoing energy. Hence, the ability of scattering experiments
to probe the quantum coherence of a gravitating source depends
crucially on the choice of scattering observables. Remarkably,
no direct measurements on the source itself are required.

The applicability of our analysis is not restricted to
gravitational interactions. The results obtained here apply
equally to scattering by Coulomb forces when a charged target
is prepared in a spatial superposition. More generally, the
formalism developed in Sec. 3 can be straightforwardly employed
for arbitrary two-body potentials, without any restriction on
the form of the scattering amplitude. Hence, electromagnetic
analogues of gravitational experiments \cite{CDABRH23,Bian25}
could provide a means of testing the predictions of our analysis
well before the corresponding gravitational experiments become
feasible. Indeed, energy-resolved neutron scattering has already been
employed to probe quantum coherence between spatially
separated configurations of microscopic systems
\cite{RMP02,ACMRS05}.

\section*{Acknowledgements}
  We acknowledge support by the COST Action CA23115 ``Relativistic Quantum Information".

\end{document}